\documentclass[aps,prr,twocolumn,superscriptaddress,showpacs,amsfonts,amsmath,floatfix]{revtex4-2}

\usepackage{amsmath, amsfonts, amssymb, amsthm, bbm}
\usepackage[normalem]{ulem}
\usepackage{dsfont}
\usepackage[T1]{fontenc}
\usepackage{enumitem}

\usepackage{bm}
\usepackage{mathtools}
\usepackage{graphicx}
\usepackage{epstopdf}
\usepackage{epsfig}
\usepackage{dcolumn}
\usepackage{bm}
\usepackage{times}
\usepackage{physics}
\usepackage{booktabs}

\usepackage{listings}
\usepackage[table,xcdraw]{xcolor}
\usepackage{multirow}
\usepackage{colortbl}

\usepackage{pifont}

\input{Qcircuit}
\newcommand{\targMinus}{*+<.02em,.02em>{\xy ="i","i"-<.39em,0em>;"i"+<.39em,0em> **\dir{-}, "i"-<0em,.39em>;"i"+<0em,.39em> **\dir{},"i"*\xycircle<.4em>{} \endxy} \qw}

\newcommand*{\starnr}{\stepcounter{equation}\tag{\theequation}}


\usepackage{xurl} 
\usepackage{orcidlink}
\usepackage{hyperref}
\hypersetup{breaklinks=true} 

\begin{document}
\title{Finite squeezing analysis of all-Gaussian universality with the Gottesman-Kitaev-Preskill code}

\author{Eduardo Bardales España}
\affiliation{Department of Microtechnology and Nanoscience, Chalmers University of Technology, Göteborg SE-412 96, Sweden}
\author{Cameron Calcluth}
\affiliation{Department of Microtechnology and Nanoscience, Chalmers University of Technology, Göteborg SE-412 96, Sweden}
\affiliation{Mathematical Institute, University of Oxford, Woodstock Road, Oxford OX2 6GG, United Kingdom}
\author{Timo Hillmann}
\affiliation{Department of Microtechnology and Nanoscience, Chalmers University of Technology, Göteborg SE-412 96, Sweden}
\affiliation{School of Physics, University of Sydney, Sydney, NSW 2006, Australia}
\author{Laura García-Álvarez}
\affiliation{Department of Microtechnology and Nanoscience, Chalmers University of Technology, Göteborg SE-412 96, Sweden}
\author{Alessandro Ferraro}
\affiliation{Department of Physics, University of Milan, Milan 20122, Italy}
\author{Giulia Ferrini}
\affiliation{Department of Microtechnology and Nanoscience, Chalmers University of Technology, Göteborg SE-412 96, Sweden}

\begin{abstract}
Gottesman-Kitaev-Preskill (GKP) states offer a promising way to encode qubits into the modes of a bosonic field and enable reliable quantum error correction. 
A circuit for generating magic GKP states was proposed by B.Q. Baragiola et al. [Phys. Rev. Lett. 123, 200502 (2019)], exploiting ideal, infinitely squeezed GKP auxiliary states prepared in a stabilizer state, and otherwise all-Gaussian quantum circuits with input vacuum state. 
While this solution is, in principle, appealing because it is well adapted to photonic circuits, it was unknown whether the proposed circuit was practically viable, because any meaningful state can only have finite energy. 
Here, we perform a detailed analysis of the output states of that circuit in the realistic case where the auxiliary GKP states have finite energy.
We analyze the logical content of such states, as well as their quality for potential quantum error correction schemes.
We provide an indication that for sufficiently high values of the input squeezing (around 
$13.15\text{dB}$), producing useful magic GKP states might still be possible. 
We further analyze the circuit output when the input vacuum state itself is replaced with a finitely squeezed GKP state, and show that in this case, only an even narrower squeezing regime might yield useful output magic states. 
We connect this finding to previous results on the simulatability of Gaussian circuits with squeezed GKP states.
\end{abstract}

\maketitle
\section{Introduction}

Quantum information processing with bosonic encodings has emerged as a promising route to scalable, fault-tolerant quantum computation. Unlike discrete-variable architectures, which distribute redundancy across multiple physical systems, bosonic codes exploit the infinite-dimensional Hilbert space of a single harmonic oscillator to encode quantum information and protect it against noise. This feature offers potential advantages in both hardware efficiency and quantum error correction (QEC)~\cite{yoshikawa2016,chen2014,cai2017,larsen2019,deng2023gaussian,madsen2022quantum,gouzien2023performance,sivak2023real,brock2024quantumerrorcorrectionqudits,de2022error,konno2024logical,reglade2024quantum,ruiz2024ldpccatcodeslowoverheadquantum,ni2023beating,Tzitrin2021,Grimsmo2021}. Among bosonic encodings, the Gottesman-Kitaev-Preskill (GKP) code~\cite{gottesman2001} occupies a distinguished position. Experimental demonstrations have shown that GKP encoding can extend the lifetime of quantum information in microwave cavities coupled to superconducting circuits~\cite{sivak2023real,brock2024quantumerrorcorrectionqudits}, while GKP error-correction protocols have been realized in trapped-ion systems~\cite{de2022error,matsos2024robust,matsos2409universal,fontbote2026error}. Moreover, the generation of photonic GKP states has witnessed rapid experimental progress~\cite{konno2024logical,aghaee2025scaling,yu2026extensibleuniversalphotonicquantum}.

A particularly attractive feature of the GKP encoding is that all logical Clifford operations can be implemented using Gaussian operations, namely transformations generated by Hamiltonians that are at most quadratic in the field quadratures~\cite{gottesman2001}. Universal quantum computation, however, additionally requires access to non-Clifford resources. A standard approach is magic-state injection and distillation~\cite{bravyi2005}, in which multiple noisy copies of a magic state with fidelity above a threshold are converted into fewer higher-quality copies. Consequently, the preparation of distillable logical magic states constitutes a central primitive for fault-tolerant GKP-based quantum computation.

In platforms featuring strong nonlinear interactions, such as microwave cavities coupled to superconducting qubits, arbitrary GKP-encoded states can in principle be prepared directly~\cite{sivak2023real,brock2024quantumerrorcorrectionqudits}. In photonic architectures, by contrast, the preparation of nonstabilizer GKP states remains considerably more challenging. Existing state-generation protocols based on Gaussian circuits and input non-Gaussian states, such as breeding cat states~\cite{Weigand2018}  
 are primarily designed to produce stabilizer GKP states. Ref.~\cite{baragiola2019} proposed a Gaussian protocol for generating GKP magic states by interfering two ideal logical-$0$ GKP states and the vacuum, followed by homodyne measurements and conditional displacements. Remarkably, for any measurement outcome, the resulting state possesses a fidelity above the threshold required for magic-state distillation~\cite{bravyi2005}.

The protocol of Ref.~\cite{baragiola2019}, however, assumes ideal GKP states. Such states correspond to infinitely squeezed grid states and therefore possess infinite energy, rendering them unphysical. Experimentally realizable GKP states necessarily have finite squeezing, and the robustness of magic-state generation against finite-energy effects remains largely unexplored. While finite squeezing has been studied in the context of GKP error correction, teleportation-based protocols, and measurement-based quantum computation~\cite{c8hk-v1qf,marqversen2025impactfinitesqueezingnearterm,hillmann2021performance}, its impact on the generation of GKP magic states and the resulting implications for fault-tolerant quantum computation have not been systematically investigated.

In this work, we address this question by analyzing the magic-state generation protocol of Ref.~\cite{baragiola2019} in the experimentally relevant regime of finitely squeezed GKP states. Specifically, we quantify the probability of obtaining a useful magic state, namely one that remains distillable to a high-fidelity $H$-type magic state. Our analysis combines a subsystem decomposition of the encoded logical information with the notion of effective squeezing~\cite{Weigand2018}, allowing us to characterize both the logical content and the quality of the generated states. In doing so, we identify the squeezing regimes in which the protocol continues to yield fault-tolerant non-Clifford resources.

A related study was recently reported in Ref.~\cite{hosseinynejad2025realisticgkpstabilizerstates}, which considered the  teleportation of non-Clifford gates using a different circuit involving two finitely squeezed  GKP "sensor" states (i.e., grid states which do not encode any quantum information). While that framework provides valuable analytical insight into the logical gates achievable with finitely squeezed grid states, it is tailored to a specific class of inputs and does not readily extend to arbitrary initial states.

Motivated also by recent advances in the classical simulation of GKP circuits composed of Gaussian operations and homodyne measurements~\cite{garcia-alvarez2020,calcluth2022,calcluth2023,calcluth2025classical}, we further investigate the behavior of the protocol when all three input modes are initialized in finitely squeezed GKP states of equal squeezing. Existing simulation results establish efficient classical simulability for Gaussian circuits acting on ideal stabilizer GKP states, but they do not extend to realistic finite-squeezing regimes, for which the computational complexity remains largely open. Here we show that, despite finite-energy effects, there exists a narrow but nontrivial squeezing window in which the protocol has a probability of successfully generating GKP magic states with fidelities above the distillation threshold.

The remainder of the paper is organized as follows: In Sec.~\ref{se:background}, we present the background needed to understand our results, and in particular, a reminder of the circuit introduced in Ref.~\cite{baragiola2019}, including the projector operators capturing the effect of such a circuit of projecting an arbitrary input state onto the logical GKP subspace. In Sec.~\ref {se:finite-squeezing analysis}, we derive analytically how such projector operators are modified when the auxiliary GKP states have finite squeezing and present the numerical results computing the output state with realistic auxiliary GKP states, for the case of an input vacuum state, thereby extending the results of Ref.~\cite {baragiola2019}. In Sec.~\ref{sec:numerics-input-realistic-GKP} we study the output of the circuit when, instead of vacuum, the input state consists of a realistic GKP state, with the same squeezing level as the one in the auxiliary modes. 
Finally, in Sec.~\ref{sec:conclusions} we present our conclusive remarks. 

\section{Background}
\label{se:background}

Here we introduce the necessary background to understand our results, briefly reviewing the GKP encoding, magic state distillation, how magic GKP states can be prepared using the circuit outlined in Ref.~\cite{baragiola2019}, the stabilizer subsystem decomposition, and effective squeezing.
Throughout this paper, the quadrature operators are defined with the normalization convention of
\begin{equation}\label{eqn:Quadratures}
\hat{q} = \frac{1}{\sqrt{2}} \left(\hat{a} + \hat{a}^\dagger \right) \hspace{5mm} \hat{p} = \frac{i}{\sqrt{2}} \left(\hat{a}^\dagger - \hat{a} \right),
\end{equation}
which matches the one used in Ref.~\cite{baragiola2019}, and yields vacuum fluctuations $\langle\Delta q\rangle_{\text{vac}}^2 = \langle\Delta p\rangle_{\text{vac}}^2 =1/2$.

\subsection{GKP states for universal quantum computation}\label{subsec:GKP_universal}

Within the ideal GKP code, a qubit is encoded  in non-normalizable states of an oscillator with codewords 
\begin{equation}\label{eqn:GKP_ideal}
\ket{j_\text{GKP}} = \sum_{n= -\infty}^\infty \ket{\sqrt{\pi}(2n + j) }_q, \hspace{5mm} j = 0,1,
\end{equation}
where we indicate with $\ket{s}_q$ the generalized eigenstates of the $\hat q$ operator, $\hat q \ket{s}_q= s\ket{s}_q$.
The logical  $\Bar{Z}$ and $\Bar{X}$ operators are given respectively by the operators $\Bar{Z} = \exp{i\hat{q}\sqrt{\pi}}$ and $\Bar{X} = \exp{-i\hat{p}\sqrt{\pi}}$.

The states in Eq.~(\ref{eqn:GKP_ideal}) are clearly non-normalizable, and therefore non-physical, as they would call for infinite energy to exist. 
A realistic version of GKP-encoded states can be defined as a normalized damping of the ideal GKP state, parametrized by $\Delta \geq 0$
\begin{equation}\label{eqn:GKP_real}
\ket{j_\text{GKP}^\Delta} = N_{j, \Delta} e^{-\Delta^2 \hat{n}} \ket{j_\text{GKP}}
\end{equation}
where $\hat{n} = \hat{a}^\dagger \hat{a}$ and $N_{j, \Delta}$ is the necessary normalization. In this notation, following for instance the supplemental material of Ref.~\cite{menicucci2014a}, higher values of $\Delta$ represent a lower amount of squeezing in $q$ quadrature, with $\Delta\to0$ implying infinite squeezing, and $\Delta \to \infty$ meaning no squeezing, leaving just a vacuum state. An analysis of the properties and stabilizers of realistic Gottesman-Kitaev-Preskill states is given, for instance, in Ref.~\cite{PhysRevLett.125.260509}. The equivalence relationships between different representations of realistic GKP states are studied in~\cite{matsuura2020}. 

\subsection{Magic states and magic state distillation}

Magic states are quantum states that promote otherwise simulatable Clifford circuits to universal quantum computation via gate teleportation. For instance, the $H$-states are the 12 possible  qubit states obtained from applying Clifford operations on
\begin{equation}\label{eqn:Magic_H}
\ket{H} = \cos \left( \frac{\pi}{8} \right) \ket{0} + \sin \left( \frac{\pi}{8} \right) \ket{1}.
\end{equation}

Bravyi and Kitaev~\cite{bravyi2005} showed that a noisy magic state with fidelity to the perfect $H$-type state above a fidelity threshold, namely 
\begin{equation}\label{eqn:MSD_thrs}
F^* = \frac{1 + 2^{-1/2}}{2} \approx 0.853,
\end{equation} 
can be purified using only gates within the Clifford group to reach arbitrary fidelity to the target magic state, for which a procedure called Magic State Distillation (MSD) is performed: the basic idea is to encode several noisy magic states into a quantum error-correcting code and use syndrome measurements plus postselection to suppress errors. Successful rounds probabilistically output fewer magic states with higher fidelity, and repeating the protocol can arbitrarily reduce the error rate (provided, as said, the initial noise lies below a threshold). 
Magic state distillation is currently one of the dominant overhead costs in large-scale fault-tolerant architectures based on surface codes and related stabilizer codes. As we will see in the following section, this implies that the availability of high-quality GKP states is important for reducing said overhead required for encoded magic state distillation.

\subsection{All-Gaussian universality with Gottesman-Kitaev-Preskill states}

\begin{figure}[!b]
        \centering
        $$
        \hspace{0.7cm}
        \Qcircuit @C=0.6em @R=.4em {
        \lstick{\hat{\rho}}              & \qw & \ctrl{1}    & \qw               &  \gate{\hat{X}(-t_q)}      & \qw           & \targMinus & \qw               & \qw                      &  \gate{\hat{Z}(-t_p)}   & \qw  & \qw \\
        \lstick{\ket{0_{\text{GKP}}^\Delta}}   & \qw & \control\qw & \measureD{\hat{p}} & \control \cw \cwx   & \lstick{t_q} \\
        \lstick{\ket{0_{\text{GKP}}^\Delta}}   & \qw & \qw         &\qw                &\qw  & \qw                 & \ctrl{-2}\qw  & \qw   & \measureD{\hat{p}} & \control \cw \cwx[-2]    & \lstick{t_p} 
        }
     $$
         \caption{CV circuit capable of producing noisy magic states that we consider in this work. The state $\ket{0_{\text{GKP}}^\Delta}$ corresponds to encoded GKP states on auxiliary modes, characterized by squeezing level $\Delta$. Homodyne measurements are performed after the entangling of each auxiliary mode to the input mode. $\hat{X}$ and $\hat{Z}$ gates are implemented on the input mode to produce quadrature shifts dependent on the outcome $t_q$ and $t_p$ of such measurements. The controlled gate with the symbol $\ominus$, shown in each circuit, denotes the inverse of the SUM gate, namely $e^{i\hat{q}_2 \hat{p}_0}$~\cite{noh2022}. }
         \label{fig:Gadget_perfect}
    \end{figure}
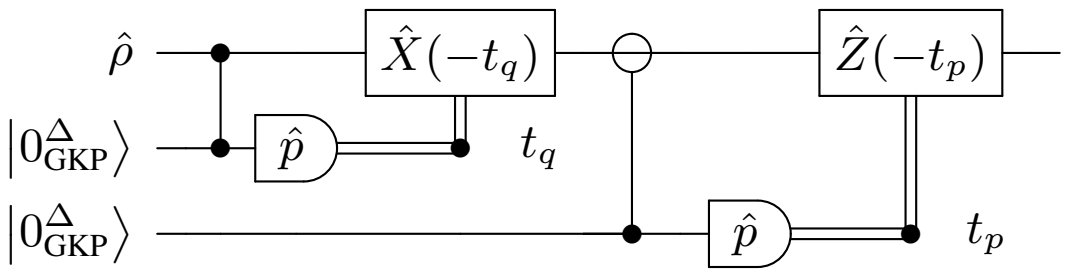

In Ref.~\cite{baragiola2019}, it was shown that the circuit of Fig.~\ref{fig:Gadget_perfect}---for the case when the squeezing in the auxiliary GKP states is infinite---produces a noisy $H$-type magic state after inputting a vacuum state as $\ket{0}_{\text{vac}}$ or a thermal state below some temperature.
In particular, for the case of a vacuum state input, other than a zero-measure set of points in the local minima of the fidelity landscape as a function of the measurement outcomes $t_q,t_p$, all outcomes yield an output state with fidelity above the threshold $F^*$ for magic state distillation. The fidelity is taken with respect to the closest one of 12 possible magic $H$-type states. The probability of obtaining an output state that is above the threshold for magic state distillation is therefore one.
For the case of infinitely squeezed GKP states, the expression of the projector operators that describe the effect on the input state of the circuit in Fig.~\ref{fig:Gadget_perfect} is 
\begin{equation}\label{eqn:Gadget_perfect}
\hat K_{EC}^p (t_p) \hat K_{EC}^q (t_q) = \hat{\Pi}_{\text{GKP}} \hat{Z}_0 (-t_p) \hat{X}_0 (-t_q),
\end{equation}
where
\begin{equation*}
\hat{\Pi}_{\text{GKP}} = \ket{0_{\text{GKP}}}\bra{0_{\text{GKP}}} +  \ket{1_{\text{GKP}}}\bra{1_{\text{GKP}}}
\end{equation*}
is the projector on the GKP code space, and
\begin{equation*}
\hat{X} (s) = e^{-is\hat{p}} \hspace{5mm} \hat{Z} (s) = e^{is\hat{q}}
\end{equation*}
are displacement operators, here applied to the first mode, denoted with the suffix ``$0$''. For the self-consistency and readability of this manuscript, in Appendix~\ref{App:calculations gadget Nick} we report the details of the analytic derivation of the circuit in Ref.~\cite{baragiola2019}.
Note that for each outcome, a different version of a noisy $H$ state is produced. However, using Clifford operations, it is possible to twirl each state onto the $H$-axis, then apply adaptive depolarizing operations to make all $k$ states identical. The resulting set of states will all have a fidelity to the $H$-state equal to that of the set of states with the lowest fidelity to the $H$-state~\cite{calcluth2023}.

\subsection{Stabilizer subsystem decomposition}

Subsystem decompositions (SSDs) are a family of methods to project continuous-variable states onto discrete-variable ones, allowing for associating logical qubit content to a CV state~\cite{pantaleoni2020,pantaleoni2022,Shaw2024}. In particular, the stabilizer SSD \cite{Shaw2024} does this by factoring the infinite-dimensional Hilbert space $\mathcal H$ into a finite-dimensional logical subsystem $\mathcal L$ and an infinite-dimensional stabilizer subsystem $\mathcal S$, i.e., $\mathcal H=\mathcal L \otimes \mathcal S$. By tracing out the stabilizer subsystem, we are left with a finite-dimensional density matrix, $\hat\rho_{\hat \Pi}=\Tr_{\mathcal S}(\hat \rho)$. This logical state can be identified in terms of the position basis of the CV state as~\cite{Calcluth2024}
\begin{align}\label{eqn:SSD_diag}
    &\bra{l}\hat \rho_\Pi\ket{l}= \nonumber\\
     & \int^{\frac{\sqrt{\pi}}{2}}_{-\frac{\sqrt{\pi}}{2}} \dd r_q  \sum_{n\in \mathbb Z}\prescript{}{q}{\bra{(2n+l)\sqrt\pi+r_q}} \hat \rho \ket{(2n+l)\sqrt\pi+r_q}_q
\end{align}
for the diagonal terms of the matrix where $l \in \{0,1\}$, and the off-diagonal term is calculated as
\begin{align}\label{eqn:SSD_offdiag}
    &\bra{0}\hat \rho_\Pi\ket{1} \nonumber =\\
    & \frac{1}{\pi}\int^{\frac{\sqrt{\pi}}{2}}_{-\frac{\sqrt{\pi}}{2}} \dd r_q  \sum_{n,n'\in \mathbb Z}(-1)^{n}\frac{2}{(1-2n)} \nonumber\\
    & \times  \prescript{}{q}{\bra{2(n+n')\sqrt\pi+r_q}} \hat\rho \ket{(2n'+1)\sqrt\pi+r_q}_q.
\end{align}
Hence, with such a mapping, we can ``decode'' a continuous-variable state into a qubit state, by effectively projecting it onto the computational subspace of a perfect GKP code.

\subsection{Effective squeezing}
\label{sec:eff-sq}
Effective squeezing was introduced in Refs.~\cite{terhal2017,Weigand2018,weigand2020} as a measure of  the quality of a GKP state, by assigning an uncertainty value to the measurement of the displacement operator in the corresponding quadrature; for a GKP state with density matrix $\hat{\rho}$, the effective squeezing is
\begin{equation}\label{eqn:Eff_sqz}
\Delta_r=\frac{1}{\sqrt{2\pi}}\sqrt{\ln  |\textrm{Tr} [\hat{S}_r(2\sqrt{\pi}) \hat{\rho}] |^{-2}},
\end{equation}
where $r$ is either $q$ or $p$, and can be interpreted as a measure (the related to Holevo phase variance \cite{terhal2017}) of how close the state $\hat{\rho}$ is to an eigenstate of the quadrature displacement operator $\hat{S}_r(2\sqrt{\pi})$, such that $\hat{S}_{q}(v) = \exp\left(i v \hat{q}\right)$ and $\hat{S}_p (v) = \exp\left(-i v \hat{p}\right)$. 
From Eq.~\ref{eqn:Eff_sqz} we see that for an ideal, infinitely squeezed grid state, one has $\Delta_q =\Delta_p = 0$, while for the vacuum state we have $\Delta_q = \Delta_p = 1$. More generally, for a highly squeezed realistic GKP state, one has
\begin{equation}\label{eqn:Eff_vs_real}
\Delta_r^2 \approx \sinh \Delta^2 \cosh \Delta^2.
\end{equation}
Hence, in order to assess the usefulness of the  GKP states at the output of the circuit in Fig.~\ref{fig:Gadget_perfect}, we will use effective squeezing and refer to the threshold introduced further ahead in this section.

Note that alternative measures of the quality of squeezed states can be defined, e.g., nonlinear squeezing~\cite{marek2024,  kuchar2026efficientcharacterizationgeneralgottesmankitaevpreskill}. This is a more general notion defined through reduced fluctuations of nonlinear quadrature operators. 
In the asymptotic limit of highly squeezed noise-symmetric approximate GKP states, nonlinear squeezing scales monotonically with effective GKP squeezing, so they behave almost equivalently as indicators of the GKP quality. Therefore, we will focus here on effective squeezing. 

A threshold of usefulness for effective squeezing can be taken as the result from Ref.~\cite{noh2022}, where by concatenating a surface code with finitely squeezed GKP-encoded qubits, it is shown that a fault-tolerant quantum memory is achieved only above a finite squeezing threshold. Under the assumption that finite GKP squeezing constitutes the dominant noise mechanism, and using the twirling approximation, they estimated this threshold to be approximately $\Delta_{\text{dB}} = 9.9$dB, which corresponds to $\Delta_r = 10^{-9.9/20} \approx 0.32$, where
\begin{equation}\label{eqn:sq-db}
    \Delta_{\text{dB}} = - 10 \log_{10} \Delta_r^2/\Delta_{0}^2,
\end{equation}
and where the vacuum effective squeezing is given by $\Delta_{0} = 1$, as can be calculated with Eq.~(\ref{eqn:Eff_sqz}).

Such a value was also used as a reference value to evaluate the quality of GKP states in Ref.~\cite{blair2025faulttolerantquantumcomputationuniversal}. 
In this paper, we will use this threshold as a benchmark for assessing the production of useful magic GKP states. We note that this threshold is also in relatively close agreement with the value of 10.1dB found for photonic architectures in Ref.~\cite{Tzitrin2021}.

\section{Output state and its logical content for finitely squeezed auxiliary GKP states}
\label{se:finite-squeezing analysis}

We now present the analytical calculation of the circuit effect when the squeezing of the auxiliary GKP states is finite in terms of the projector operator associated with the circuit, and then analyze the logical content of the resulting state.

\subsection{Analytical calculation of the projector and output state}

To calculate the output state of the circuit in Fig.~\ref{fig:Gadget_perfect}, we evaluate the action of the projector operators applied to the vacuum input state $\ket{0}_{\text{vac}}$. 
We first calculate the expression for the projection operators $\tilde K^{q}_{EC}(t_q)$ and $\tilde K^{p}_{EC}(t_p)$ obtained by replacing the infinitely squeezed GKP states with the realistic GKP states in Eq.~(\ref{eqn:Gadget_perfect}). This, as shown in Appendix~\ref{App:calculations finite squeezing}, results in
\begin{align}
        \tilde K^{q}_{EC}(t_q) =
          v_{\ket{0_\text{GKP}^\Delta}}(\hat{q}_0) \hat{X}_{0}(-t_q),
    \end{align}
    where $v_{\ket{0_\text{GKP}^\Delta}}$ is the momentum representation of the $\ket{0_\text{GKP}^\Delta}$ wavefunction. Performing a similar calculation for $\tilde K^p_{EC}$ yields
    \begin{align}
        \tilde K^{p}_{EC}(t_p)
        = v_{\ket{0_\text{GKP}^\Delta}}(\hat{p}_0)  \hat{Z}_{0}(-t_p).
    \end{align}
  
Note that the finite-squeezing Kraus operators can also be derived from an alternative, but approximately equivalent definition of realistic GKP states, provided along with the original definition of the encoding in~\cite{gottesman2001}, as a superposition of displaced squeezed vacuum states.
Finally, combining the action of the two projectors makes it possible to express the wave function in the position representation for the output state of the circuit of Fig.~\ref{fig:Gadget_perfect}, in the case where the input state is the vacuum $ \ket{0}_{\text{vac}}$, obtaining 
\begin{equation}\label{eqn:Gadget_imperfect}
\prescript{}{q_0}{\bra{x}} \tilde K^{p}_{EC}(t_p) \tilde K^{q}_{EC}(t_q)\ket{0}_{\text{vac}} = \mathcal{N}\sum_{n,l \in \mathbb{Z}} A_{nl} e^{-\frac{(x - \mu_{nl})^2}{2W^2}},
\end{equation}
whose parameters $A_{nl},\mu_{nl}, W$ and $\mathcal{N}$ are defined in Appendix~\ref{App:calculations finite squeezing} along with the details of the calculation.

We now want to understand how close the output state in Eq.~(\ref{eqn:Gadget_imperfect}) is to the closest GKP-encoded $H$-type state.  Crucially, while the output state for the case of Ref.~\cite{baragiola2019} lives in the computational space of the perfect GKP code, and it is therefore directly possible to estimate its fidelity to the $H$ state by looking at its Bloch vector, in the case where the auxiliary GKP states are finitely squeezed, there is not a unique way to associate a logical content to the output state. 
To do so, we resort to the stabilizer subsystem decomposition.  
We apply the SSD to the output state in Eq.~\eqref{eqn:Gadget_imperfect}, and compute the Bloch vector of the resulting state. Performing the SSD of the output state of the circuit in Fig.~\ref{fig:Gadget_perfect} is a complex numerical task that requires extensive computational resources and pre-processing, as we detail in Appendix~\ref{appendix-numerics}. The results of this analysis are presented in the next subsection.

\subsection{Analysis of the logical content of the circuit output state with stabilizer subsystem decomposition} 
\label{sec:numerics-finite-squeezing}

Here we present the numerical results of the logical content of the output state of the circuit in Fig.~\ref{fig:Gadget_perfect}, at various values of the squeezing parameter in the auxiliary GKP states.

\begin{figure}[htbp]
\centering
\includegraphics[width=\linewidth]{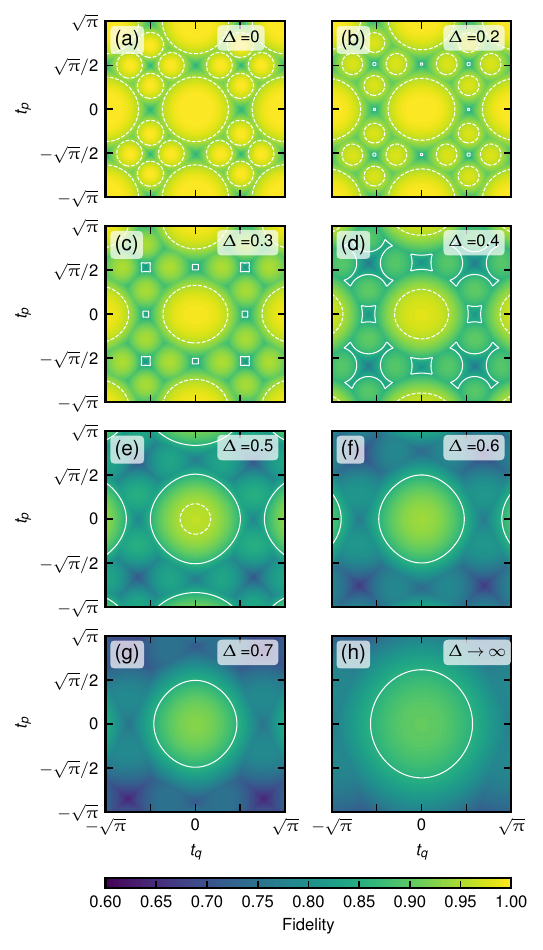}

\caption{Numerical calculations of fidelity for the circuit's outcome state at eight different values of the squeezing parameter $\Delta$ of the auxiliary GKP states; the input state is the vacuum. The white solid line indicates the distillation threshold value $F^*$ for $H$-states, and the dotted line represents $F = 0.95$. The plot in panel (a), at $\Delta = 0$, corresponds to the original results of Ref.~\cite{baragiola2019}. Note that for all other panels, despite we graphically represent the fidelity relative to the same range of outcomes $t_q \in [- \sqrt{\pi},\sqrt{\pi}], t_p \in [- \sqrt{\pi},\sqrt{\pi}]$, for the case of finite squeezing the fidelity heat map is not perfectly periodic. This implies that, in order to compute e.g. the probability in Figs.~\ref{fig:Succ_prob} and \ref{fig:Thresholds}, we need to compute the fidelity of producing an output state above the threshold for magic state distillation  for all outcomes, see also Appendix~\ref{appendix-numerics} for more details.}
\label{fig:Fidelities_sqzd}
\end{figure}

In Fig.~\ref{fig:Fidelities_sqzd} we plot the fidelity to the closest $H$ state of the output state in Eq.~(\ref{eqn:Gadget_imperfect}) after applying the stabilizer subsystem decomposition for various levels of the squeezing parameter $\Delta$ of the auxiliary squeezed states $\ket{0_{\text{GKP}}^\Delta}$ as defined in Eq.~(\ref{eqn:GKP_real}).
For each outcome of the homodyne measurements in Fig.~\ref{fig:Gadget_perfect}, we compute the output state and apply SSD; thus, the fidelity is shown as a color map.
With a white solid line, we plot the contour of the distillable region, which corresponds to the region of points with fidelity higher than $F^*$. 
As a white dashed line, we also show regions of fidelity $F > 0.95$ to get a notion of the circuit's usefulness for high-fidelity applications.
While for infinitely squeezed auxiliary GKP states (panel (a), reproducing Fig.~(2a) of Ref.~\cite{baragiola2019}), all outcomes $t_q$ and $t_p$ yield a distillable state, apart from a set of points with zero-measure, we see that the effect of finite squeezing in the auxiliary GKP states is that finitely large regions of non-distillable points open. 
These regions grow larger as we reduce the squeezing in the auxiliary GKP states. For the cases with realistic GKP auxiliaries, the resulting fidelity maps are not perfectly periodic, creating the need to simulate the whole space of possible measurement to calculate the success probabilities in Figs.~\ref{fig:Succ_prob} and \ref{fig:Thresholds}. The details about these simulations are explained in Appendix~\ref{appendix-numerics}.

However, the fidelity of the encoded GKP state to the target magic state alone is not a sufficient metric. This can be seen in Fig.~\ref{fig:Fidelities_sqzd}, panel (h), with $\Delta \rightarrow \infty$. In this case, despite the fidelity plot displaying a region of points above the threshold for magic-state distillation, all three input modes are in the vacuum state, and the circuit reduces to a fully Gaussian circuit, unable to yield magic states~\cite{mari2012, veitch2012}.
In particular, in this case the output state is a Gaussian state with some squeezing in the $p$ quadrature; we provide its Wigner function in Fig.~\ref{fig:Wigner_inVac}, while in Appendix~\ref{App:analytical-calculation-with-vacuum-state} we calculate its density matrix analytically along with the corresponding SSD, in particular in Eqs.~(\ref{eqn:Semi_anlyt_diag}) and (\ref{eqn:Semi_anlyt_offdiag}). This analytical calculation serves as a check on the code's output for $\Delta\rightarrow\infty$.
Therefore, we also analyze the effective squeezing, introduced in Sec.~\ref{sec:eff-sq}. 
In order to establish whether our generated output magic GKP states have the potential to serve in meaningful QEC protocols, here we consider the threshold value appearing in the mentioned studies of concatenation of GKP states with the surface code with the twirling approximation \cite{noh2022}, introduced in Sec.~\ref{sec:eff-sq} as well.

In Fig.~\ref{fig:Succ_prob}, we provide the effective squeezing of the generated output state together with the success probability that the generated state is above the threshold for magic state distillation, weighted by the probability of each measurement outcome $(t_q,t_p)$. This success probability is calculated as the fraction of points that fall within the distillability threshold.
For  $\Delta = 0$, corresponding to infinite squeezing in the auxiliary GKP states, all outcomes correspond to an output state above the magic state distillation threshold, except for a zero-measure set of points $t_q$,$t_p$.
When the squeezing decreases and non-distillable regions open, as shown in Fig.~\ref{fig:Fidelities_sqzd}, the success probability decreases until it reaches a local minimum near $\Delta = 0.85$. 
For $\Delta$ higher than that minimum, the high effective squeezing shows that we are far from a practical GKP state in that regime. 
Using interpolation of the numerical results, the intersection with the effective squeezing threshold is found at input squeezing value $\Delta \approx 0.22$, marked by a red line in Fig.~\ref{fig:Succ_prob}. It is notable that, at large $\Delta$ values, the effective squeezing values for different measurement outcomes start diverging significantly from each other.
In Fig.~\ref{fig:Wigner_inVac}, first panel, we plot the Wigner function of the state obtained near this utility zone, showing a magic GKP state for the representative case of outcome $\mathbf{t}=0$.
In the second and third panels, instead, we plot the Wigner function of the states corresponding to the point of maximum effective squeezing, yielding the worst-case scenario for the outcomes $t_q$ and $t_p$, for $\Delta = 0.7$ and $\Delta = 0.95$ respectively. These Wigner functions exhibit very little negativity, implying poor quality for the generated GKP states int his regime. The last panel of the same figure shows the output state for zero squeezing of the auxiliary GKP states $\Delta \rightarrow \infty$.

\begin{figure}
\centering
\includegraphics[width=\linewidth]{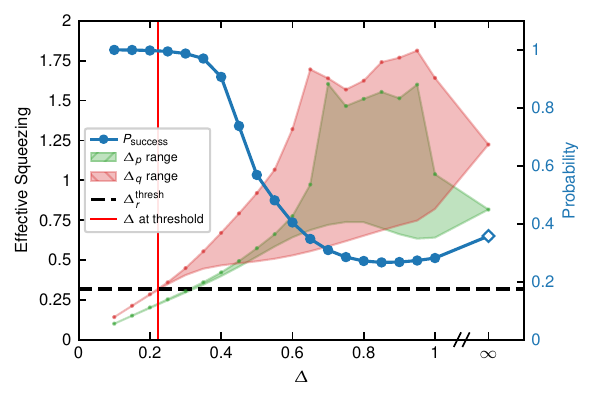}
\caption{Success probability of the circuit producing a distillable magic state with a vacuum input. Normalized counts of the fidelity values above the distillation threshold for each value $\Delta$, multiplied by the probability of each individual $\mathbf{t}$ outcome of measurement. Maximum and minimum values of effective squeezing in both quadratures at each value of $\Delta$ are also presented, with absolute maxima of $\Delta_q$ and $\Delta_p$ at $\Delta = 0.95, 0.7$, respectively. The dashed black line represents the value of effective squeezing needed for fault-tolerance with GKP code concatenated to surface code from Ref.~\cite{noh2022}, and the red line corresponds to the point at which the effective squeezing in $q$ crosses that threshold.} 
\label{fig:Succ_prob}
\end{figure}
\begin{figure}[htbp]
\centering
\includegraphics[width=\linewidth]{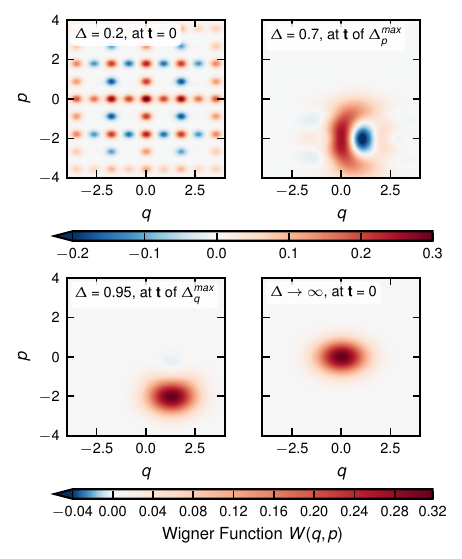}
\caption{Wigner function of four output states. The first and last panels are high squeezing and no squeezing in the input, respectively. The second and third are at the point of maximum effective squeezing in the $q$- and $p$-quadratures as shown in Fig.~\ref{fig:Succ_prob} for $\Delta=0.7,0.95$, respectively.}
\label{fig:Wigner_inVac}
\end{figure}

Another point worth analyzing is the probability of obtaining fidelity values above a variable threshold for various squeezing levels $\Delta$. We present this set of probabilities in Fig.~\ref{fig:Thresholds}. We see that with decreasing squeezing, the probability of obtaining output states with high fidelity to the $H$ state diminishes at all fixed threshold fidelities.
\begin{figure}
\centering
\includegraphics[width=\linewidth]{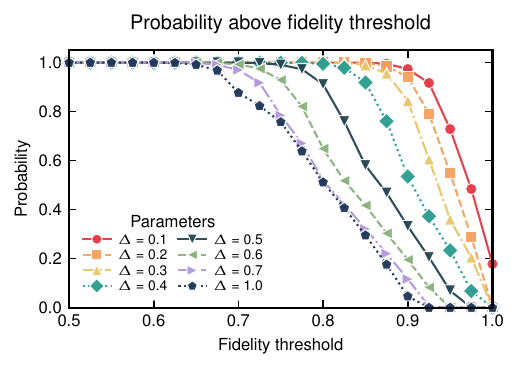}
\caption{Probability of obtaining fidelity values above a variable threshold, for different values of $\Delta$. The probabilities here presented are calculated in the same way as the success Probability of Fig.~\ref{fig:Succ_prob}.}
\label{fig:Thresholds}
\end{figure}

In summary, the effective squeezing threshold, along with the Wigner function plots, paint a more restrictive picture than the fidelity maps alone. Just from looking at the fidelity alone, it seems like there may be a significant probability of obtaining distillable magic states from even low-squeezing auxiliary GKP states. However, this is not the case. 
When we also consider effective squeezing and require it to lie under the utility threshold $\Delta_r \approx 0.32$, it is clear that only the highest-squeezing auxiliary GKP states can be used in QEC protocols. More precisely, when accounting for both fidelity distillation threshold and effective squeezing threshold, only the interval of squeezing corresponding to $\Delta \leq 0.22$ (i.e., squeezing higher than $13.15$dB, when using relation (\ref{eqn:Eff_vs_real}) and Eq.~(\ref{eqn:sq-db})) results in resourceful output states. 

It is a natural question to ask whether there could be other input states, rather than the vacuum, that would produce higher-quality magic states. 
In the following section, we leverage the freedom in the circuit that we consider (Fig.~\ref{fig:Gadget_perfect}) to analyze the output when a finitely squeezed GKP state with the same squeezing degree as the auxiliary GKP states is present at the input. 

\section{Changing the input state to a finitely-squeezed GKP state}
\label{sec:numerics-input-realistic-GKP}

Here we study the output of the circuit when, instead of vacuum, the input state consists of a realistic GKP state with the same squeezing level as the one in the auxiliary modes, i.e. $\hat{\rho} = \ket{0_{\text{GKP}}^\Delta} \bra{0_{\text{GKP}}^\Delta}$, whose mathematical expression is provided in Appendix~\ref{App:calculations finite squeezing}.
Hence, the same realistic GKP state is present at the input of each of the three modes of the circuit of Fig.~\ref{fig:Gadget_perfect}.
We expect the circuit to fail to produce useful magic states in the limit of infinite squeezing, due to the results in Refs.~\cite{garcia-alvarez2020, calcluth2022, calcluth2023, calcluth2025classical}, which provide algorithms for the classical efficient simulation of general Gaussian circuits with input ideal stabilizer states.
At the same time, in the regime of very low squeezing, the circuit consists of three modes all in the vacuum state, undergoing Gaussian operations and measurements; it is known that such circuits, too, are classically efficiently simulatable \cite{bartlett2002, veitch2012, mari2012, rahimi-keshari2016}.
The open question is whether there is a squeezing regime in which the circuit can produce useful magic states.   

\begin{figure}[h!]
\centering
\includegraphics[width=\linewidth]{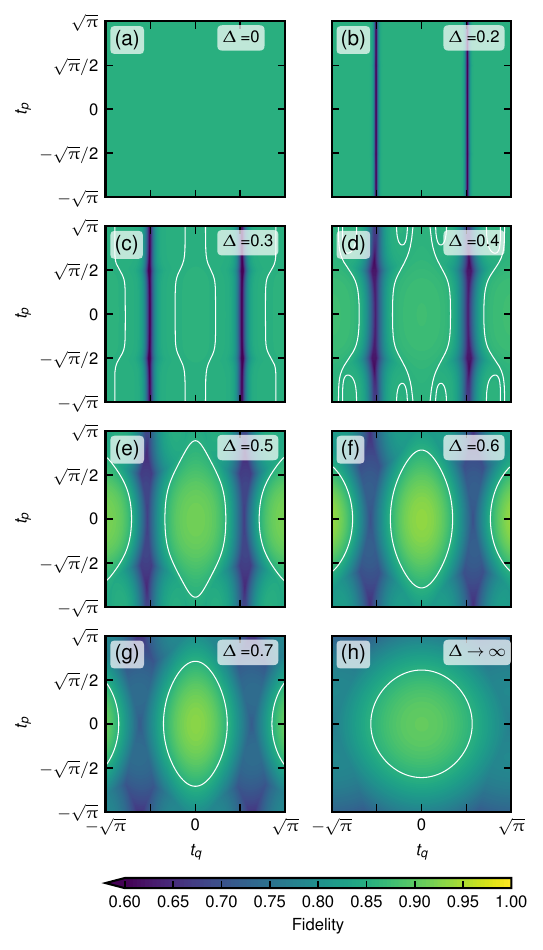}
\caption{Numerical calculations of fidelity for the circuit's outcome state at eight different values of the squeezing parameter $\Delta$ of the auxiliary GKP states along with an identical input state. The white solid line indicates the distillation threshold value $F^*$ for $H$-states. The output of infinite squeezing yields GKP stabilizer states that sit right at the threshold and are thus not distillable; therefore, we draw the lines at $F^* + 10^{-6}$ to show when the threshold is actually crossed. Note that even in this case, as in Fig.~\ref{fig:Fidelities_sqzd}, despite we graphically represent the fidelity relative to the range of outcomes $t_q \in [- \sqrt{\pi},\sqrt{\pi}], t_p \in [- \sqrt{\pi},\sqrt{\pi}]$, the fidelity heat map is not  periodic. This implies that, in order to compute e.g. the probability in Figs.~\ref{fig:Succ_prob_GKP} and \ref{fig:Wigner_inGKP}, we need to compute the fidelity of producing an output state above the threshold for magic state distillation  for all outcomes.}
\label{fig:Fidelities_GKP}
\end{figure}

\begin{figure}
\centering
\includegraphics[width=\linewidth]{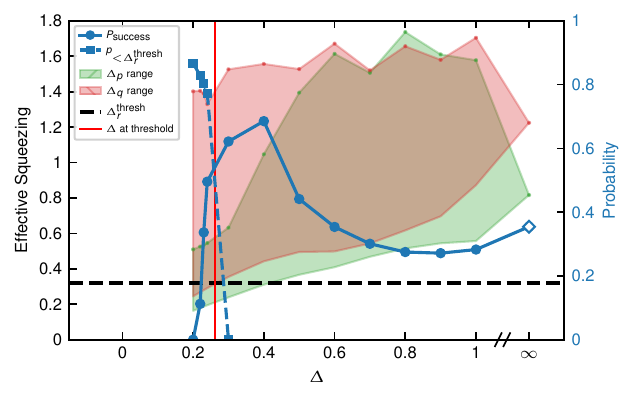}
\caption{Success probability to produce a distillable magic state with an input GKP state identical to the auxiliary GKP states. Maximum and minimum values of effective squeezing in both quadratures at each value of $\Delta$ are also presented. The dashed black line represents the value of effective squeezing needed for fault-tolerance with GKP code concatenated to surface code from Ref.~\cite{noh2022}. The red line represents the intersection between the minimum output value of effective squeezing in $q$ and the QEC utility threshold. The dashed blue line corresponds to the fraction of the points $(t_q,t_p)$ whose effective squeezing values are under the fault-tolerance threshold for both quadratures.}
\label{fig:Succ_prob_GKP}
\end{figure}

To answer this question, we examine how the output state evolves as a function of the squeezing level. 
We start by analyzing the case where the three states are infinitely squeezed GKP states $\ket{0_{\text{GKP}}}$. We note that after the control-$Z$ operation, the initial state will remain a logical zero state.
Measuring in the momentum basis will produce a multiple of $\sqrt \pi$, since the peaks of the zero-logical GKP state in the momentum basis lie at these multiples. 
After a displacement by $n\sqrt\pi$, the state will either be a $0$-logical state if $n$ is even or a $1$-logical state if $n$ is odd.
The inverse of the SUM gate also acts as the identity on the input state. Finally, measuring the final mode in the momentum basis yields a multiple of $\sqrt \pi$, which again shifts the input state by that amount. 
Therefore, the final output state will be a $0$- or $1$-logical state with even probability. As such, the output state will always be a GKP stabilizer state, and so the protocol fails to produce a magic state. This can be seen in the panel (a) of Fig.~\ref{fig:Fidelities_GKP}, where the fidelity to an $H$-type state is below the threshold for MSD for each of the outcomes $t_q$, $t_p$, as well as in Fig.~\ref{fig:Succ_prob_GKP} (first point). 
This observation is consistent with the results in Refs.~\cite{garcia-alvarez2020, calcluth2022, calcluth2023, calcluth2025classical}, where algorithms for the classical simulation of infinitely squeezed, GKP stabilizer states in combination with Gaussian circuits are provided.
Similarly, numerical simulations of the fidelity of the output state to the $H$ state in the high squeezing limit (panel (b) of Fig.~\ref{fig:Fidelities_GKP}) sit right at the MSD fidelity threshold. 
For lower squeezing, regions of homodyne outcomes yielding fidelity above the threshold for distillability open up, as shown in panels (c) to (h) of Fig.~\ref{fig:Fidelities_GKP}. However, the fidelities never reach the higher condition of $F > 0.95$ represented by the white dashed lines in Fig.~\ref{fig:Fidelities_sqzd}, which already clues us into the deficiencies of this variation of the circuit in comparison to its vacuum-input version. Even in this case, the simulations face the same lack of periodicity as in Section~\ref{se:finite-squeezing analysis}, see Appendix~\ref{appendix-numerics} for details.

In Fig.~\ref{fig:Succ_prob_GKP}, we analyze finite squeezing and success probability of producing a magic state above the distillation threshold $F^*$. We also plot the probability of the effective squeezing to be within the utility region $\Delta_\text{thresh} \leq 0.32$.  
Unlike the case of the input vacuum state presented earlier, the effective squeezing presents wider divergence between the maximum and minimum values at individual $\Delta$ points, and the maximum effective squeezing in $q$ over the measurement outcomes is never within the threshold $\Delta_\text{thresh} \approx 0.32$ calculated before. 
Along with the null success probability of the highest squeezing instances simulated, the window of squeezing values $\Delta$ in which there exists a non-negligible probability of producing a distillable $H$-type state, with acceptable quality as defined with effective squeezing, is narrowed down to around $(0.2,0.26]$ by $\Delta_q^{min}$. 
Within this interval, simulations show that a significant portion of the points meet both the fidelity and effective-squeezing thresholds, with up to $49\%$ total success probability for $\Delta = 0.24$, that is, points $(t_q, t_p)$ that fulfill both the required thresholds at the same time. 

\begin{figure}[htbp]
\centering
\includegraphics[width=\linewidth]{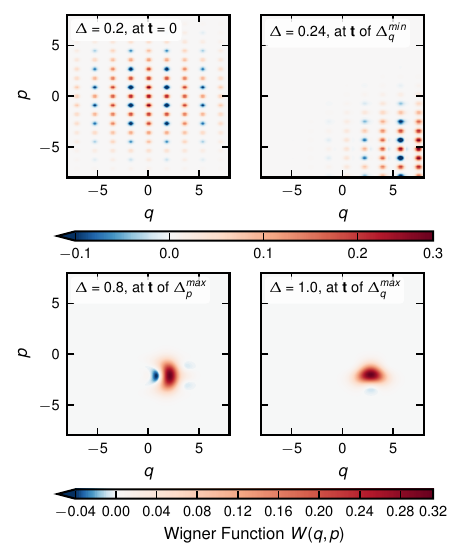}
\caption{Wigner function of four output states: first panel for high squeezing with no total success probability, second for a value up to a stabilizer displacement, and the last two corresponding to the point of maximum effective squeezing in the $q$- and $p$-quadratures as shown in Fig.~\ref{fig:Succ_prob_GKP} for $\Delta=1.0$ and $0.8$.}
\label{fig:Wigner_inGKP}
\end{figure}

States produced at the output of the circuit for such high squeezing regime are visualized in Fig.~\ref{fig:Wigner_inGKP}. The first panel shows the state corresponding to outcome $\mathbf{t}=0$,  yielding a GKP state close to the 0-logical state. The second panel of the same figure corresponding to $\Delta = 0.24$, instead, shows a distillable GKP state (with fidelity just above threshold), corresponding to  the minimum value of effective squeezing in $q$. Going beyond that region, no output state from the circuit is at the same time above fidelity distillation threshold $F^*$ and of sufficiently high quality to be a resource for QEC applications. This is also evident in the Wigner functions of the states with maximum effective squeezing values (third and fourth panels of Fig.~\ref{fig:Wigner_inGKP}), which show very small negative-value regions.

\begin{figure}
\centering
\includegraphics[width=\linewidth]{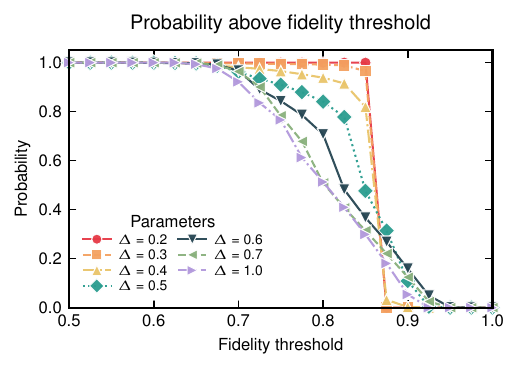}
\caption{Probability of obtaining fidelity values above a variable threshold, for different values of $\Delta$, here for the case of realistic GKP input state.}
\label{fig:Thresholds_GKP}
\end{figure}

In the variable threshold plots of Fig.~\ref{fig:Thresholds_GKP}, for the three highest squeezing (lowest $\Delta$ values), the probability of obtaining a fidelity above the threshold value drops to $0$ or close to $0$ after $F^* = 0.85$. 

Interpreting these results, it is interesting and counterintuitive that introducing finiteness in the squeezing parameter, which can be considered a form of noise, is actually effective at producing magic in the GKP computational subspace, which is necessary for quantum advantage. A similar effect was observed in Ref.~\cite{harris2025logical} for losses, where acting with a loss channel on computational-basis GKP states produces magic GKP states. 
\section{Conclusions}
\label{sec:conclusions}

In this work, we investigated the generation of GKP magic states using the all-Gaussian protocol of Ref.~\cite{baragiola2019} under realistic conditions, where the auxiliary GKP states are finitely and equally squeezed. Our results provide a quantitative assessment of the robustness of this protocol against finite-energy effects and establish the parameter regimes in which the generated states remain useful for fault-tolerant quantum computation. In particular, we identified a narrow range of auxiliary input squeezing values for which the protocol produces distillable magic states, with sufficiently high effective squeezing for fault-tolerance applications~\cite{noh2022}. We further showed that replacing the vacuum input with an additional finitely squeezed GKP state of identical squeezing substantially reduces this viable parameter region and makes its success probabilistic, highlighting the delicate interplay between finite squeezing and logical non-Clifford resources.

These findings clarify the practical requirements for magic-state generation in photonic GKP architectures. While the ideal-state analysis of Ref.~\cite{baragiola2019} guarantees the production of distillable magic states for all measurement outcomes, our work demonstrates that finite squeezing can significantly restrict this behavior. As a consequence, the generation of useful GKP magic states emerges as a more demanding task than the preparation of stabilizer GKP states.

Several open questions naturally follow from our analysis. A central problem is to determine, for a fixed auxiliary-state squeezing level, the optimal input states and Gaussian processing required to maximize the probability of generating distillable magic states. Progress in this direction has recently been reported for ideal auxiliary GKP states in Ref.~\cite{DavidArzani2026improvedGKPmagicstatesnonGaussinputs}; extending such optimization strategies to realistic finite-squeezing regimes remains an important challenge. It would also be valuable to investigate more general classes of auxiliary GKP states, including unequal squeezing among modes and asymmetric GKP states when $\kappa$ has no dependence $\Delta$, which may provide additional flexibility for reducing the non-Gaussian resources required for magic-state preparation.

Beyond the figures of merit considered here, alternative characterizations of GKP magic-state quality may offer further insight. In particular, it would be interesting to relate logical magic content and effective squeezing to other nonclassicality measures, such as nonlinear squeezing~\cite{kuchar2026efficientcharacterizationgeneralgottesmankitaevpreskill}. An equally important direction concerns the role of these finite-squeezing effects in full fault-tolerant architectures, for example in schemes where GKP qubits are concatenated with surface-code constructions and subsequently subjected to logical magic-state distillation~\cite{gidney2023cleaner,li2015magic}.

Finally, our results also raise relevant questions regarding classical simulation. Existing efficient simulation algorithms for GKP circuits rely on the assumption of ideal stabilizer GKP states~\cite{garcia-alvarez2020,calcluth2022,calcluth2023,calcluth2025classical} and do not extend to arbitrary finite-squeezing regimes. Although we have shown that useful magic states arise only within a restricted range of squeezing parameters, the computational complexity of simulating such circuits remains largely unexplored. Understanding the boundary between classically tractable and intractable finite-squeezing GKP computations therefore constitutes an important open problem at the intersection of continuous-variable quantum information, fault tolerance, and quantum computational complexity.

\section*{AI Use Disclosure}

This work was developed with the assistance of Claude (Anthropic, model \texttt{claude-opus-5-5}) to optimize the codes used for the numerical computations and to support the derivation of expressions in equations Eq.(\ref{eqn:Kraus_finite_q}) to Eq.(\ref{eqn:Wf_out}),  as well as to improve parts of the text of the manuscript.

A previous version of the coding and of the analytical calculations was done using the original definition of realistic GKP given in Ref.~\cite{gottesman2001}, with all its elements calculated and simulated by hand. This model, however, proved to be computationally intractable with the resources available, and thus we turned to LLM support to find a more viable alternative.

\acknowledgments
We acknowledge Francesco Arzani, Ulysse Chabaud, Sharon David, Jack Davis, and Ambjörn Joki for useful discussions. A.F., E.B.E. and G.F.\ acknowledge funding from the European Union’s Horizon Europe Framework Programme (EIC Pathfinder Challenge project Veriqub) under Grant Agreement No. 101114899.
G.F.\ acknowledges financial support from the Swedish Research Council (Vetenskapsrådet) through the project grant DAIQUIRI and from the Olle Engkvist foundation. G.F.,\ L.G.-Á.,\ T.H.\ and C.C.\ acknowledge support from the Knut and Alice Wallenberg Foundation through the Wallenberg Center for Quantum Technology (WACQT). C.C. acknowledges support from the
Wenner-Gren Foundations, the Royal Physiographic Society of Lund, the Lars Hiertas Minne Foundation, and Somerville College, University of Oxford, through a Fulford Junior Research Fellowship.
T.H. acknowledges support from the Defense Science and Technologies Group (DSTG) and the Advanced Strategic Capabilities Accelerator (ASCA) through its Emerging and Disruptive Technologies (EDT) Program.
We acknowledge computational support from the Swedish National Infrastructure for Computing (SNIC) at C3SE (cluster VERA).
The code used to derive all the results of this paper is available at \url{https://github.com/eabe96/Finite_squeezing_gadget}.

\appendix

\section{Details of the analytical derivation of the circuit effect}

Here we present in detail the derivation of the operators projecting the input state into the computational basis of the GKP code. First, we reproduce here for convenience and in greater detail the case of the circuit with ideal GKP states introduced in Ref.~\cite{baragiola2019}. Then, we study the case of realistic auxiliary GKP states.
\subsection{Analytical derivation of the circuit effect with ideal auxiliary GKP states, extended from \cite{baragiola2019}}
\label{App:calculations gadget Nick}

Ref.~\cite{baragiola2019} defines a pair of projector operators, which combination describes the effect of the circuit in Fig.~\ref{fig:Gadget_perfect}. Indicating with $\prescript{}{p_1}{\bra{t}}$  the eigenbra of the $\hat{p}$ operator on mode 1, $\prescript{}{p}{\bra{t}} \hat{p} =  \prescript{}{p}{\bra{t}} t$, it is possible to evaluate explicitely this projector as
    \begin{align}
        &\hat K^{q}_{EC}(t)\nonumber\\
        =& \hat{X}_0(-t) \prescript{}{p_1}{\bra{t}} \hat{C}_Z \ket{0_{\text{GKP}}}_1\nonumber\\
        =& \int \dd{s} \prescript{}{p_1}{\bra{t}} \hat{X}_0(-t)e^{i\hat{q}_0 \hat{q}_1}\psi_{0,\text{GKP}}(s)\ket{s}_{q_1}\nonumber\\
        =& \int \dd{s} \prescript{}{p_1}{\bra{t}}\hat{X}_0(-t)e^{i\hat{q}_0 \hat{q}_1} \hat{X}_0(t)\hat{X}_0(-t)\psi_{0,\text{GKP}}(s)\ket{s}_{q_1}\nonumber\\
        =& \int \dd{s} \prescript{}{p_1}{\bra{t}} \hat{X}_0(-t)e^{i\hat{q}_0 s}\hat{X}_0(t)\hat{X}_0(-t)\psi_{0,\text{GKP}}(s)\ket{s}_{q_1}\nonumber\\
        =& \int \dd{s} e^{i \left(\hat{q}_0 +t\right)s} \prescript{}{p_1}{\bra{t}\ket{s}}_{q_1} \hat{X}_0(-t)\psi_{0,\text{GKP}}(s)\nonumber\\
        =& \frac{1}{\sqrt{2\pi}} \int \dd{s} e^{i \left(\hat{q}_0 +t\right)s}e^{-its}\hat{X}_0(-t)\psi_{0,\text{GKP}}(s)\nonumber\\
        =& \left[\frac{1}{\sqrt{2\pi}} \int \dd{s} e^{i \hat{q}_0 s}\psi_{0,\text{GKP}}(s)\right]\hat{X}_0(-t)\nonumber\\
        =& \int \dd{r} \left[\frac{1}{\sqrt{2\pi}} \int \dd{s} e^{i \hat{q}_0 s}\psi_{0,\text{GKP}}(s)\right]\ket{r}_{q_0}\prescript{}{q_0}{\bra{r}}\hat{X}_0(-t)\nonumber\\
        =& \int \dd{r} \left[\frac{1}{\sqrt{2\pi}} \int \dd{s} e^{i rs}\psi_{0,\text{GKP}}(s)\right]\ket{r}_{q_0}\prescript{}{q_0}{\bra{r}}\hat{X}_0(-t)\nonumber\\
        =& \int \dd{r} \tilde \psi_{0,\text{GKP}}(r)\ket{r}_{q_0}\prescript{}{q_0}{\bra{r}}\hat{X}_0(-t)\nonumber\\
        =& \tilde \psi_{0,\text{GKP}}(\hat{q}) \hat{X}_0(-t),
    \end{align}
where $\tilde \psi_{0,\text{GKP}}(r)$ is the Fourier transform of the GKP wave function in the position representation, and $\hat X_{0}$ acts on the input state. The $\hat{C}_Z$ operation is spanned over both modes.

Similarly, we find the momentum Kraus operator as
\begin{align}\label{eqn:Kraus_perfect_F}
    \hat K^{p}_{EC}(t)=&\hat{F}_0^\dagger \hat K^{q}_{EC}(t)\hat{F}_0\nonumber\\
    =& \hat{F}_0^\dagger \tilde\psi_{0,\text{GKP}}(\hat{q})\hat{X}_0(-t) \hat{F}_0\nonumber\\
    =& \hat{F}_0^\dagger \tilde\psi_{0,\text{GKP}}(\hat{q}) \hat{F}_0 \hat{F}_0^\dagger \hat{X}_0(-t) \hat{F}_0\nonumber\\
    =& \hat{F}_0^\dagger \tilde\psi_{0,\text{GKP}}(\hat{q}) \hat{F}_0\hat{Z}_0(-t)\nonumber\\
    =& \hat{F}_0^\dagger  \int \dd{s} \tilde\psi_{0,\text{GKP}}(s)\ket{s}_{q_0}\prescript{}{q_0}{\bra{s}} \hat{F}_0\hat{Z}_0(-t)\nonumber\\
    =&\int \dd{s} \tilde\psi_{0,\text{GKP}}(s)\ket{s}_{p_0}\prescript{}{p_0}{\bra{s}} \hat{Z}_0(-t)\nonumber\\
    =&\tilde\psi_{0,\text{GKP}}(\hat{p}) \hat{Z}_0(-t).
\end{align}

Combining these two Kraus operators gives us the identity in the logical basis, up to some transformation $\hat{K}_{EC}(\mathbf t)=\tilde\psi_{0,\text{GKP}}(\hat{p})\tilde \psi_{0,\text{GKP}}(\hat{q})\hat{V}(-\mathbf t)$. The identity operator is simply the first two operations without the translation. I.e., we use that
\begin{align}
    \tilde\psi_{0,\text{GKP}}(\hat r)=\int \dd{s} \tilde\psi_{0,\text{GKP}}(s)\ket{s}_r\prescript{}{r}{\bra{s}}
\end{align}
to find
\begin{align}
    &\tilde\psi_{0,\text{GKP}}(\hat{p})\tilde\psi_{0,\text{GKP}}(\hat{q}) \nonumber \\ 
    &= \int \dd{s} \tilde\psi_{0,\text{GKP}}(s)\ket{s}_p\prescript{}{p}{\bra{s}}\int \dd{s}' \tilde\psi_{0,\text{GKP}}(s')\ket{s'}_q\prescript{}{q}{\bra{s'}}\nonumber\\
    &= \int \dd{s} \int \dd{s}'\tilde\psi_{0,\text{GKP}}(s)\tilde\psi_{0,\text{GKP}}(s')\ket{s}_p\prescript{}{p}{\braket{s}{s'}_q}\prescript{}{q}{\bra{s'}}.
\end{align}
which can be simplified to
\begin{align*}
        \tilde\psi_{0,\text{GKP}}&(\hat{p})\tilde\psi_{0,\text{GKP}}(\hat{q})  \nonumber\\
        = \sum_{n,n'}&\int \dd{s} \dd{s}' \delta(s-n\sqrt\pi)\delta(s'-n'\sqrt\pi) e^{-iss'}\ket{s}_p\prescript{}{q}{\bra{s'}}\nonumber\\
        = \sum_{n,n'}& e^{-inn'\pi}\ket{n\sqrt\pi}_p\prescript{}{q}{\bra{n'\sqrt\pi}}\nonumber\\
        = \sum_{n,n'}& (-1)^{nn'}\ket{n\sqrt\pi}_p\prescript{}{q}{\bra{n'\sqrt\pi}}\nonumber\\
        = \sum_{n,n'}& \ket{n\sqrt\pi}_p\bigg[(-1)^{2n'n}\prescript{}{q}{\bra{2n'\sqrt\pi}} \nonumber \\
        &+(-1)^{(2n'+1)n}\prescript{}{q}{\bra{(2n'+1)\sqrt\pi}}\bigg]\nonumber\\
        = \sum_{n,n'}& \ket{n\sqrt\pi}_p\left(\prescript{}{q}{\bra{2n'\sqrt\pi}}+(-1)^n\prescript{}{q}{\bra{(2n'+1)\sqrt\pi}}\right)\nonumber\\
        = \sum_{n,n'}& \ket{n\sqrt\pi}_p\prescript{}{q}{\bra{2n'\sqrt\pi}} +e^{-in\pi}\ket{n\sqrt\pi}_p\prescript{}{q}{\bra{(2n'+1)\sqrt\pi}}\nonumber\\
\end{align*}
\begin{align}
        = \sum_{n,n'}& \ket{n\sqrt\pi}_p\prescript{}{q}{\bra{2n'\sqrt\pi}} \nonumber \\
        &+e^{-i\sqrt\pi \hat{p}}\ket{n\sqrt\pi}_p\prescript{}{q}{\bra{(2n'+1)\sqrt\pi}}e^{-i\sqrt\pi \hat{p}}e^{i\sqrt\pi \hat{p}} \nonumber\\
        = \sum_{n,n'}& \ket{n\sqrt\pi}_p\prescript{}{q}{\bra{2n'\sqrt\pi}} \nonumber \\
        +\sum_{n,n'}&\hat{X}(\sqrt\pi)\ket{n\sqrt\pi}_p\prescript{}{q}{\bra{2n'\sqrt\pi}}\hat{X}(-\sqrt\pi).
\end{align}
Then, since we have
\begin{align}
  &  \sum_{n,n'} \ket{n\sqrt\pi}_p\prescript{}{q}{\bra{2n'\sqrt\pi}} \nonumber\\
    =& \int \dd{s} \int \dd{s}' \sum_{n,n'} \delta(s-n\sqrt\pi)\delta(s'-2n'\sqrt\pi) \ket{s}_p\prescript{}{q}{\bra{s'}} \nonumber\\
    &=\int \dd{s} \int \dd{s}' \tilde\psi_{0,\text{GKP}}(s)\psi_{\ket{0_{\text{GKP}}}}(s') \ket{s}_p\prescript{}{q}{\bra{s'}}\nonumber\\
    &=\int \dd{s} \tilde\psi_{0,\text{GKP}}(s)\ket{s}_p \int \dd{s}' \psi_{\ket{0_{\text{GKP}}}}(s') \prescript{}{q}{\bra{s'}}\nonumber\\
    &=\ket{0_{\text{GKP}}}\bra{0_{\text{GKP}}},
    \end{align}
we can write
    \begin{align}
        &\tilde\psi_{0,\text{GKP}}(\hat{p})\tilde\psi_{0,\text{GKP}}(\hat{q}) \nonumber\\
        =& \ket{0_{\text{GKP}}}\bra{0_{\text{GKP}}}+\hat{X}(\sqrt\pi)\ket{0_{\text{GKP}}}\bra{0_{\text{GKP}}}\hat{X}(-\sqrt\pi) \nonumber\\ =& \ket{0_{\text{GKP}}}\bra{0_{\text{GKP}}}+\ket{1_{\text{GKP}}}\bra{1_{\text{GKP}}}.
    \end{align}

    For instance, the action of the identity operator (i.e., in the case that the result of both measurements is $t_q= t_p=0$) on the vacuum gives
    \begin{align}
        \hat{\Pi}_{\text{GKP}}\ket{0}_\text{vac} =&\left(\ket{0_{\text{GKP}}}\bra{0_{\text{GKP}}}+\ket{1_{\text{GKP}}}\bra{1_{\text{GKP}}}\right)\ket{0}\nonumber\\
        =& \bra{0_{\text{GKP}}} \ket{0}\ket{0_{\text{GKP}}}+ \bra{1_{\text{GKP}}} \ket{0}\ket{1_{\text{GKP}}},
    \end{align}
    whereby we can evaluate the coefficients as
    \begin{align}
        \bra{0_{\text{GKP}}} \ket{0}_\text{vac} =& N_0 \int \dd{x}\sum_{n=-\infty}^\infty e^{-x^2/2} \prescript{}{q}{\braket{2n\sqrt\pi}{x}_q}\nonumber\\
        =& N_0\sum_{n=-\infty}^\infty e^{-(2n)^2\pi/2}
    \end{align}
    and
    \begin{align}
        \bra{1_{\text{GKP}}} \ket{0}_\text{vac} =& N_0 \int \dd{x}\sum_{n=-\infty}^\infty e^{-x^2/2}\prescript{}{q}{\braket{(2n+1)\sqrt\pi}{x}}_q\nonumber
        \\  =& N_0 \sum_{n=-\infty}^\infty e^{-(2n+1)^2\pi/2},
    \end{align}
    where $N_0$ is the normalization factor of the vacuum. We find that $\frac{\bra{0_{\text{GKP}}} \ket{0}_{\text{vac}}}{\bra{1_{\text{GKP}}} \ket{0}_{\text{vac}}}=\cot(\frac\pi 8)$ and hence we can write
    \begin{align}
        \hat{\Pi}_{\text{GKP}}\ket{0}_\text{vac} =& \cos(\frac\pi 8)\ket{0_{\text{GKP}}}+ \sin(\frac\pi 8)\ket{1_{\text{GKP}}},
    \end{align}
yielding the $H$ magic state. This state corresponds to the point at the origin of the plot in panel (a) of Fig.~\ref{fig:Fidelities_sqzd}.
\subsection{Analytical derivation of the circuit effect with finitely squeezed auxiliary GKP states}
\label{App:calculations finite squeezing}

The finite squeezing version of the circuit is exactly the same as the circuit in the infinite squeezing case, except now the logical states $\ket{0_{\text{GKP}}}$ in mode 1 and 2 will be replaced by finite squeezing versions $\ket{0_{\text{GKP}}^\Delta}$ as given in Eq.~(\ref{eqn:GKP_real}).

This means that the $q$-Kraus operator can be expressed as
\begin{align*}\label{eqn:Kraus_finite_q}
    \tilde K^{q}_{EC}(t_q)=& \hat{X}_{0}(-t_q) \prescript{}{p_1}{\bra{t_q}} \hat{C}_Z \ket{0_{\text{GKP}}^\Delta}_{q_1}\nonumber\\
    =& \hat{X}_{0}(-t_q) \prescript{}{p_1}{\bra{t_q}} \hat{C}_Z e^{-\Delta^2 \hat{n}_1} \ket{0_{\text{GKP}}}_{q_1}. \nonumber
\end{align*}
If we establish $c = \sech \Delta^2$ and $\kappa = \tanh \Delta^2$, we can use the fact that the damping operator is just a re-scaled quantum harmonic oscillator evolution operator, so its know propagator can be used starting with the basic form~\cite{Condon_1937}
\begin{equation}\label{eqn:QHO_propag}
\prescript{}{q}{\bra{x}} e^{-it\hat{H}}\ket{y}_q = \frac{1}{\sqrt{2 i\pi \sin t}} e^{\frac{i}{2\sin t} \left[\left(x^2 + y^2\right)\cos t - 2xy \right]}.
\end{equation}
Without loss of generality, we separate the evolution operator
\begin{equation*}
e^{-it\hat{H}} = e^{-\frac{i}{2}t}e^{-it \hat{n}} \rightarrow e^{-it \hat{n}}
\end{equation*}
and have a change of variables $t = \Delta^2/i$ that turns trigonometric functions into hyperbolic. Expanding the terms with these operations, and using the identity $\tanh^2 \theta + \sech^2 \theta = 1$ to complete a square binomial, we reach
\begin{equation*}
\prescript{}{q}{\bra{x}e^{-\Delta^2 \hat{n}}\ket{y}}_q = \frac{e^{\frac{\Delta^2}{2}}}{\sqrt{2\pi\sinh \Delta^2}} e^{-\frac{\kappa}{2}y^2} e^{-\frac{(x - yc)^2}{2\kappa}}.
\end{equation*}
Note that 
\begin{equation*}
\lim_{\Delta \rightarrow \infty} \frac{e^{\frac{\Delta^2}{2}}}{\sqrt{2\pi\sinh \Delta^2}} = \frac{1}{\sqrt{\pi}}.
\end{equation*}
Now we apply this formula to find the effect of the damping operator on the ideal $\ket{0_\text{GKP}}$ in the position basis $\ket{x}_q$ as defined in Eq.~(\ref{eqn:GKP_ideal}), which implies $y = 2\sqrt{\pi}n$, and results in the total wavefunction
\begin{align}\label{eqn:GKP_0_damp_q}
u_{\ket{0^\Delta_\text{GKP}}}(x) = \prescript{}{q}{\bra{x}0_\text{GKP}^\Delta}\rangle = \mathcal{N}_{u,0,\Delta} \sum_n e^{-2\pi \kappa n^2} e^{- \frac{(x - 2cn\sqrt{\pi})^2}{2\kappa}}
\end{align}
In order to obtain the momentum basis version of $u_{\ket{0^\Delta_\text{GKP}}}(x)$, we compute its Fourier transform $\mathcal{F}[f(x)](p) = \frac{1}{\sqrt{2\pi}}\int \dd x f(x)e^{-ipx}$
\begin{align*}
\mathcal{F}&[u_{\ket{0^\Delta_\text{GKP}}}(x)](s) \\
&= \mathcal{N}_{u,0,\Delta}\sum_n e^{-2\pi \kappa n^2} \mathcal{F}[e^{- \frac{(x - 2cn\sqrt{\pi})^2}{2\kappa}}](s) \\
&= \mathcal{N}_{u,0,\Delta}\left(\sum_n e^{-2\pi \kappa n^2} e^{-2i csn\sqrt{\pi}}\right)\mathcal{F}[e^{- \frac{x'^2}{2\kappa}}](s) \\
&= \mathcal{N}_{u,0,\Delta}\sqrt{\kappa} e^{- \frac{\kappa s^2}{2}} \sum_n e^{-2\pi \kappa n^2} e^{-2i csn\sqrt{\pi}}.
\end{align*}
The sum can be reduced using the Poisson summation formula $\sum_{n \in \mathbb{Z}} f(n) = \sum_{m\in \mathbb{Z}} \int\dd{n} f(n) \exp\left(-2i\pi m n \right)$, yielding
\begin{align*}
&\mathcal{F}[u(x)](s) \\
&= \mathcal{N}_{u,0,\Delta}\sqrt{\kappa} e^{- \frac{\kappa s^2}{2}} \sum_m \int\dd{n} e^{-2\pi \kappa n^2} e^{-2i csn\sqrt{\pi}} e^{-2i\pi m n } \\
&= \mathcal{N}_{u,0,\Delta}\sqrt{\kappa} e^{- \frac{\kappa s^2}{2}} \sum_m \int\dd{n} e^{-2\pi \kappa n^2} e^{-ikn} \\
&= \mathcal{N}_{u,0,\Delta}\sqrt{\kappa} e^{- \frac{\kappa s^2}{2}} \sum_m \frac{1}{\sqrt{2\kappa}}e^{-\frac{k^2}{8\pi \kappa}}; \hspace{2.5mm} k = 2\sqrt{\pi}(cs + \sqrt{\pi}m)\\
&= \frac{\mathcal{N}_{u,0,\Delta}}{\sqrt{2}}  \sum_m e^{- \frac{\kappa s^2}{2}} e^{-\frac{(cs + \sqrt{\pi}m)^2}{2\kappa}}.
\end{align*}
After combining the exponential functions and completing the square binomial using $c^2 + \kappa^2 = 1$, we arrive at
\begin{align*}
\mathcal{F}[u(x)](s) = \frac{\mathcal{N}_{u,0,\Delta}}{\sqrt{2}}  \sum_m e^{- \frac{\pi\kappa m^2}{2}} e^{-\frac{(s + cm\sqrt{\pi})^2}{2\kappa}}.
\end{align*}
Given that the sum over $m$ is symmetric, $(-\infty, \infty)_{\mathbb{Z}}$, we now have an expression of the wavefunction in momentum representation
\begin{equation}\label{eqn:GKP_0_damp_p}
v_{\ket{0^\Delta_\text{GKP}}}(s) = \prescript{}{p}{\braket{s}{0_\text{GKP}^\Delta}} = \frac{\mathcal{N}_{u,0,\Delta}}{\sqrt{2}}\sum_n e^{-\frac{\pi \kappa n^2}{2}} e^{- \frac{(s - cn\sqrt{\pi})^2}{2\kappa}}.
\end{equation}
Using $\hat{C}_Z = e^{i\hat{q}_0 \hat{q}_1}$ and $\prescript{}{p_1}{\braket{t_q}{x}}_{q_1} = \frac{e^{-it_q x}}{\sqrt{2\pi}}$ we can calculate
\begin{align*}
\prescript{}{p_1}{\bra{t_q} \hat{C}_Z \ket{0_\text{GKP}^\Delta}_{q_1}} &= \prescript{}{p_1}{\bra{t_q}} e^{i\hat{q}_0 \hat{q}_1} \int \dd{x} u_{\ket{0^\Delta_\text{GKP}}}(x) \ket{x}_{q_1} \\
&= \frac{1}{\sqrt{2\pi}} \int \dd{x} u_{\ket{0^\Delta_\text{GKP}}}(x) e^{ix (\hat{q}_0 - t_q)}\\
&= v_{\ket{0^\Delta_\text{GKP}}}(\hat{q}_0 - t_q).
\end{align*}
Using $e^{it\hat{p}} f(\hat{q}) e^{-it\hat{p}} = f(\hat{q} + t)$, we are left with
\begin{align}\label{eqn:Kraus_finite_q}
\tilde K^{q}_{EC}(t_q) &= \hat{X}_{0}(-t_q) v_{\ket{0^\Delta_\text{GKP}}}(\hat{q}_0 - t_q) \nonumber \\
&= v_{\ket{0^\Delta_\text{GKP}}}(\hat{q}_0)\hat{X}_{0}(-t_q).
\end{align}

A conjugation under the Fourier quantum gate on this operator, just as with Eq.~(\ref{eqn:Kraus_perfect_F}), provides the Kraus operator for the $p$-quadrature
\begin{equation}\label{eqn:Kraus_finite_p}
\tilde K^{p}_{EC}(t_p) = v_{\ket{0^\Delta_\text{GKP}}}(\hat{p}_0) \hat{Z}_{0}(-t_p).
\end{equation}

For generality, we consider as input to the circuit a finitely squeezed GKP state with squeezing parameter $\omega$, in principle different from the squeezing parameter $\Delta$ used in the auxiliary GKP states, i.e.
\begin{equation}\label{eqn:Input_finite}
\ket{0_\text{GKP}^\omega} = N_{0, \omega}e^{-\omega^2 \hat{n}} \ket{0_\text{GKP}}
\end{equation}
with the corresponding $\kappa_\omega$ and $c_\omega$, and $N_{0, \omega}$ the normalization after applying the damping operator. Such state will reduce in particular  to a vacuum state as $\omega \rightarrow \infty$. The total output state of the circuit is given as
\begin{equation*}
\ket{\psi(t_q,t_p)} = v_{\ket{0^\Delta_\text{GKP}}}(\hat{p}_0)v_{\ket{0^\Delta_\text{GKP}}}(\hat{q}_0) \hat{D}(-t_q,-t_p)\ket{0_\text{GKP}^\omega}
\end{equation*}
where $\hat{D}(-t_q,-t_p): \psi_q (x) \rightarrow e^{-it_p x} \psi (x + t_q)$. The explicit derivation starts by taking the position representation of $\ket{0_\text{GKP}^\omega} = \int \dd{y} u_{\ket{0^\omega_\text{GKP}}}(y) \ket{y}_{q_0}$ and applying the displacement operator as presented above
\begin{equation*}
\hat{D}(-t_q,-t_p) \ket{0_\text{GKP}^\omega} = \int \dd{y} e^{-it_p y} u_{\ket{0^\omega_\text{GKP}}}(y + t_q) \ket{y}_{q_0}.
\end{equation*}
Following that, we apply $v(\hat{q}_0)$, which simply replaces $\hat{q}_0 \rightarrow y$; expanding to
\begin{align*}
&v_{\ket{0^\Delta_\text{GKP}}}(\hat{q}_0) \hat{D}(-t_q,-t_p)\ket{0_\text{GKP}^\omega}\\
&= \frac{\mathcal{N}_{u,0,\Delta}\mathcal{N}_{u,0,\omega}}{\sqrt{2}} \int \dd{y} e^{-it_p y} \sum_{n,s} e^{-\frac{\pi \kappa n^2}{2}} e^{-2\pi \kappa_\omega s^2} \\
&\times e^{- \frac{(y - cn\sqrt{\pi})^2}{2\kappa}} e^{- \frac{(y + t_q - 2c_\omega s\sqrt{\pi})^2}{2\kappa_\omega}} \ket{y}_{q_0}.
\end{align*}
It is useful to apply the Gaussian product theorem
\begin{align*}
&e^{-\frac{(y - a)^2}{2\kappa}}e^{-\frac{(y - b)^2}{2\kappa_\omega}} = e^{-\frac{(a-b)^2}{2(\kappa + \kappa_\omega)}}e^{-\frac{(y - \mu_{ns})^2}{2\sigma_h^2}}; \\
&a = cn\sqrt{\pi} \hspace{5mm} b = 2c_\omega s \sqrt{\pi} - t_q, \\
&\mu_{ns} = \frac{\kappa_\omega a + \kappa b}{\kappa_\omega + \kappa} = \frac{\kappa_\omega cn \sqrt{\pi} + \kappa(2c_\omega s \sqrt{\pi} - t_q)}{\kappa + \kappa_\omega}, \\
&m_{ns} = a - b = (cn - 2c_\omega s)\sqrt{\pi} + t_q,
\end{align*}
which yields to
\begin{align*}
&v_{\ket{0^\Delta_\text{GKP}}}(\hat{q}_0) \hat{D}(-t_q,-t_p)\ket{0_\text{GKP}^\omega}\\
&= \frac{\mathcal{N}_{u,0,\Delta}\mathcal{N}_{u,0,\omega}}{\sqrt{2}} \int \dd{y} e^{-it_p y} \sum_{n,s} e^{-\frac{\pi \kappa n^2}{2}} e^{-2\pi \kappa_\omega s^2} \\
&\times e^{-\frac{m_{ns}^2}{2(\kappa + \kappa_\omega)}}e^{-\frac{(y - \mu_{ns})^2}{2\sigma_h^2}} \ket{y}_{q_0}.
\end{align*}
Doing the product by the plane wave term as a complex shift on the Gaussian term we obtain
\begin{align*}
&v_{\ket{0^\Delta_\text{GKP}}}(\hat{q}_0) \hat{D}(-t_q,-t_p)\ket{0_\text{GKP}^\omega}\\
&= \frac{\mathcal{N}_{u,0,\Delta}\mathcal{N}_{u,0,\omega}}{\sqrt{2}} \int \dd{y} \sum_{n,s} e^{-\frac{\pi \kappa n^2}{2}} e^{-2\pi \kappa_\omega s^2} e^{-it_p \mu_{ns}} \\
&\times e^{-\frac{\sigma_h^2 t_p^2}{2}} e^{-\frac{m_{ns}^2}{2(\kappa + \kappa_\omega)}}e^{-\frac{[y - (\mu_{ns} - i\sigma_h^2 t_p)]^2}{2\sigma_h^2}} \ket{y}_{q_0}.
\end{align*}
At this point the operator $v_{\ket{0^\Delta_\text{GKP}}}(\hat{p}_0)$ is applied over a function in the position representation, so it is useful to introduce Fourier transformations as follows:
\begin{align*}
&v(\hat{p})f(q) = \frac{v(\hat{p})}{\sqrt{2\pi}}\int \dd{p} \tilde f(p) e^{ipq} = \frac{1}{\sqrt{2\pi}}\int \dd{p} v(p)\tilde f(p) e^{ipq} \\
&=\frac{1}{\sqrt{2\pi}}\int \dd{p} v(p)\left[\frac{1}{\sqrt{2\pi}}\int \dd{q'} f(q') e^{-ipq'}\right] e^{ipq} \\
&=\frac{1}{\sqrt{2\pi}}\int \dd{q'} f(q')\left[\frac{1}{\sqrt{2\pi}}\int \dd{p} v(p) e^{ip(q - q')}\right]  \\
&=\frac{1}{\sqrt{2\pi}}\int\dd{q'} f(q')u(q - q'),
\end{align*}
yielding a convolution. Taking $v(\hat{p})\rightarrow v_{\ket{0^\Delta_\text{GKP}}}(\hat{p}_0)$ (and taking its summation index as $l$) and $f(q)$ as our wavefunction so far, we obtain a convolution of Gaussian functions, which means that their variances are added $$\sigma_h^2 + \kappa = W^2,$$ their centers are added $$\mu_{ns} - i\sigma_h^2 t_p + 2cl\sqrt{\pi} = \mu_{nsl},$$ and their weights are multiplied $$e^{-\frac{\pi \kappa n^2}{2}} e^{-2\pi \kappa_\omega s^2} e^{-it_p \mu_{ns}} e^{-\frac{\sigma_h^2 t_p^2}{2}} e^{-\frac{m_{ns}^2}{2(\kappa + \kappa_\omega)}} \times e^{-2\pi \kappa l^2} = A_{nsl},$$ finally leading us to the result
\begin{align}\label{eqn:Wf_out}
\psi_{t_q,t_p} (x) &= \prescript{}{q_0}{\bra{x}{\psi(t_q,t_p)}}\rangle \nonumber \\
&\propto \sum_{n,s,l \in \mathbb{Z}} A_{nsl} e^{-\frac{(x - \mu_{nsl})^2}{2W^2}},
\end{align}
using
\begin{align*}
\sigma_h^2 &= \frac{\kappa \kappa_\omega}{\kappa + \kappa_\omega} \\
W^2 &= \frac{\kappa (\kappa + 2\kappa_\omega)}{\kappa + \kappa_\omega}\\
\mu_{ns} &= \frac{\kappa_\omega cn \sqrt{\pi} + \kappa(2c_\omega s \sqrt{\pi} - t_q)}{\kappa + \kappa_\omega} \\
\mu_{nsl} &= \mu_{ns} + 2cl\sqrt{\pi} - i\sigma_h^2 t_p \\
m_{ns} &= (cn - 2c_\omega s)\sqrt{\pi} + t_q \\
A_{nsl} &= e^{-\frac{\pi \kappa n^2}{2}} e^{-2\pi \kappa_\omega s^2} e^{-2\pi \kappa l^2}e^{-\frac{m_{ns}^2}{2(\kappa + \kappa_\omega)}} e^{-i\mu_{ns}t_p}e^{-\frac{\sigma_h^2 t_p^2}{2}}.
\end{align*}

Picking up from said result, we obtain that the output of the circuit for the vacuum state input is then a limiting case of the general expression
\begin{align}\label{eqn:Real_aux_out}
\prescript{}{q_0}{\bra{x}}\tilde K^{p}_{EC}(t_p) \tilde K^{q}_{EC}(t_q)\ket{0} &= \lim_{\omega\rightarrow\infty} \prescript{}{q}{\braket{x}{\psi(t_q,t_p)}} \nonumber \\
&\propto \sum_{n,l \in \mathbb{Z}} A_{nl} e^{-\frac{(x - \mu_{nl})^2}{2W^2}} 
\end{align}
corresponding to the case $\kappa_\omega \rightarrow 1$ and $c_\omega \rightarrow 0$, and to 
\begin{align*}
\sigma_h^2 &= \frac{\kappa}{\kappa + 1} \\
W^2 &= \frac{\kappa (\kappa + 2)}{\kappa + 1}\\
\mu_n &= \frac{cn \sqrt{\pi} - \kappa t_q}{\kappa + 1} \\
\mu_{nl} &= \mu_n + 2cl\sqrt{\pi} - i\sigma_h^2 t_p \\
m_n &= cn\sqrt{\pi} + t_q \\
A_{nl} &= e^{-\frac{\pi \kappa n^2}{2}} e^{-2\pi \kappa l^2}e^{-\frac{m_n^2}{2(\kappa + 1)}} e^{-i\mu_n t_p}e^{-\frac{\sigma_h^2 t_p^2}{2}}.
\end{align*}
Now, the expression in Eq.~(\ref{eqn:Wf_out}) has been reduced by one infinite sum.

If we further reduce the expression for the case of vacuum auxiliary states, corresponding to $\Delta\rightarrow\infty$, then we obtain the parameter values of
\begin{align*}
\sigma_h^2 &= \frac{1}{2} \\
W^2 &= \frac{3}{2}\\
\mu &= -\frac{1}{2}t_q - \frac{i}{2} t_p \\
A_{nl} &= e^{-\frac{\pi}{2}n^2}e^{-2\pi l^2} e^{-\frac{t_q^2 + t_p^2}{4}} e^{\frac{i}{2} t_q t_p},
\end{align*}
which leaves us with the output state
\begin{align}\label{eqn:Wf_3Vac}
\lim_{\Delta,\omega \rightarrow \infty} \psi_{t_q,t_p} (x) \propto e^{-\frac{(x - \mu)^2}{3}} \sum_{n,l \in \mathbb{Z}} A_{nl},
\end{align}
and the last sum can be further reduced as
\begin{equation*}
\sum_{n,l \in \mathbb{Z}} A_{nl} = e^{-\frac{t_q^2 + t_p^2}{4}} e^{\frac{i}{2} t_q t_p} \vartheta_3\left[0; e^{-\frac{\pi}{2}} \right] \vartheta_3\left[0; e^{-2\pi} \right] .
\end{equation*}

Any of these $3$ variations of the output state, Eq.(\ref{eqn:Wf_out}), Eq.(\ref{eqn:Real_aux_out}), and Eq.(\ref{eqn:Wf_3Vac}), can be compared to the $H$ state in the finitely-squeezed GKP basis, for which we first need $\ket{1_\text{GKP}^\Delta}$. Starting from the ideal case in Eq.~(\ref{eqn:GKP_ideal}) and using the same propagator as for the $0$-state, we have
\begin{equation*}
u_{\ket{1^\Delta_\text{GKP}}}(x) = \prescript{}{q} \langle x |{1_\text{GKP}^\Delta} \rangle \propto \sum_n e^{-\frac{\pi}{2} \kappa (2n + 1)^2} e^{- \frac{[x - c\sqrt{\pi}(2n + 1)]^2}{2\kappa}},
\end{equation*}
so that the realistically encoded $H$-state is
\begin{align}\label{eq:wfH}
&\ket{H_{\text{GKP}}^\Delta}
       = \cos(\frac{\pi}{8})\ket{0_{\text{GKP}}^\Delta} +\sin(\frac{\pi}{8})\ket{1_{\text{GKP}}^\Delta}\nonumber\\
       =& \sum_n\bigg(N_{0,\Delta}\cos(\frac{\pi}{8})e^{-2\pi \kappa n^2} e^{- \frac{(x - 2cn\sqrt{\pi})^2}{2\kappa}} \nonumber\\
       &+ N_{{1,\Delta}}\sin(\frac{\pi}{8})e^{-\frac{\pi}{2} \kappa (2n + 1)^2} e^{- \frac{[x - c\sqrt{\pi}(2n + 1)]^2}{2\kappa}}\bigg)\ket{x}_q.
\end{align}
In the main body of the work, however, the comparison is done against a qubit $H$-state, after projecting the CV state through a stabilizer SSD.

\subsection{Analytical calculation of the output state for three vacuum states in input}
\label{App:analytical-calculation-with-vacuum-state}

Taking the result of Eq.~(\ref{eqn:Wf_3Vac}), it is relatively straightforward to calculate its stabilizer subsystem decomposition in the position basis~\cite{Calcluth2024} where the diagonal terms of the density matrix $\hat \rho$ are calculated for $l \in \{0,1\}$ as
\begin{align}
    \langle l | \hat{\rho}_\Pi | l \rangle
    &= \int_{-\sqrt{\pi}/2}^{\sqrt{\pi}/2} \dd r_q \sum_{n} \prescript{}{q}{\langle x_\text{SSD} | \hat{\rho} | x_\text{SSD} \rangle}_q, \nonumber\\
    x_\text{SSD} &= (2n+l)\sqrt{\pi}+r_q.
\end{align}
Simplifying $|\psi_{tq,tp}(x)|^2$ from Eq.(\ref{eqn:Wf_3Vac}) yields
\begin{align}
    &\left|\psi_{t_q,t_p}\left[(2n+l)\sqrt{\pi}+r_q\right]\right|^2 \nonumber\\
    &\propto \exp\bigg\{\frac{1}{3}\bigg[-t_p^2 -2\bigg(\left((2n+l)\sqrt{\pi}+r_q\right)^2 \nonumber\\
    &\qquad +\left((2n+l)\sqrt{\pi}+r_q\right)t_q +t_q^2 \bigg) \bigg] \bigg\} \nonumber\\
    &\qquad\times \left| \vartheta_3\left(0;e^{-2\pi}\right) \vartheta_3\left(0;e^{-\pi/2}\right) \right|^2.
\end{align}
Finally, evaluating the inner integral over $r_q \in [-\sqrt{\pi}/2, \sqrt{\pi}/2]$  we arrive at
\begin{align}
     \int_{-\sqrt{\pi}/2}^{\sqrt{\pi}/2} |\psi|^2 \dd r_q &\propto \frac{1}{2} \sqrt{\frac{3\pi}{2}} e^{-\frac{t_p^2}{3} - \frac{t_q^2}{2}} \nonumber\\
     \times & \bigg[ \operatorname{erf}\left( \frac{(4n+2l+1)\sqrt{\pi}+t_q}{\sqrt{6}} \right) \nonumber\\ 
     &- \operatorname{erf}\left( \frac{(4n+2l-1)\sqrt{\pi}+t_q}{\sqrt{6}} \right) \bigg]\nonumber\\
    &\times \left| \vartheta_3\left(0;e^{-2\pi}\right) \vartheta_3\left(0;e^{-\pi/2}\right) \right|^2.
\end{align}
Hence,
\begin{align}\label{eqn:Semi_anlyt_diag}
     \bra{l} \hat{\rho}_\Pi\ket l \nonumber \propto \frac{1}{2} &\sqrt{\frac{3\pi}{2}} e^{-\frac{t_p^2}{3} - \frac{t_q^2}{2}} \left| \vartheta_3\left(0;e^{-2\pi}\right) \vartheta_3\left(0;e^{-\pi/2}\right) \right|^2 \nonumber\\ 
     \times\sum_{n\in \mathbb Z}&\bigg[ \operatorname{erf}\left( \frac{(4n+2l+1)\sqrt{\pi}+t_q}{\sqrt{6}} \right) \nonumber\\ 
     &- \operatorname{erf}\left( \frac{(4n+2l-1)\sqrt{\pi}+t_q}{\sqrt{6}} \right) \bigg].
\end{align}
For the off-diagonal terms, we use that
\begin{align}
    \langle 0 | \hat{\rho}_\Pi | 1 \rangle = \frac{1}{\pi}\sum_{n,n'\in \mathbb Z} &\frac{2(-1)^n}{1-2n} \int_{-\sqrt{\pi}/2}^{\sqrt{\pi}/2} \psi(2(n+n')\sqrt{\pi}+r_q) \nonumber\\
    & \times \psi^*((2n'+1)\sqrt{\pi}+r_q) dr_q.
\end{align}
This evaluates to
\begin{align}\label{eqn:Semi_anlyt_offdiag}
    &\langle 0 | \hat{\rho}_\Pi | 1 \rangle \hspace{1cm} \nonumber\\
    &\propto \left| \vartheta_3\left(0;e^{-2\pi}\right)\vartheta_3\left(0;e^{-\pi/2}\right)\right|^2 \nonumber \\
    & \times \sum_{n,n'\in\mathbb Z}\frac{(-1)^n}{2n-1}\sqrt{\frac{3}{2\pi}}\nonumber\\
    &\times \exp\bigg\{\frac{1}{6}\bigg[-(1-2n)^2\pi-2i(2n-1)\sqrt{\pi}t_p-2t_p^2-3t_q^2\bigg]\bigg\}\nonumber\\
    &\times \bigg[\operatorname{erf}\left(\frac{2(n+2n')\sqrt{\pi}+t_q}{\sqrt{6}}\right)\nonumber\\
    &\qquad -\operatorname{erf}\left(\frac{2(n+2n'+1)\sqrt{\pi}+t_q}{\sqrt{6}}\right)\bigg].
\end{align}

\section{Details on the numerical simulation}
\label{appendix-numerics}

Figs.~\ref{fig:Fidelities_sqzd} and ~\ref{fig:Fidelities_GKP} were obtained through a Python simulation of the circuit output state previously calculated. The grid resolution of the simulation is $100\times 100$ points for each $\sqrt{\pi}\times \sqrt{\pi}$ section. 
To determine the limits of the simulation of the fidelity to the target magic state in the $(t_q,t_p)$ space, tests of the code were run to find where the probabilities of measurement outcomes decayed to a $10^{-6}$ fraction of its peak at the center $(t_q = 0, t_p = 0)$.

The expression of the output states in Eq.~(\ref{eqn:Gadget_imperfect}) and Eq.~(\ref{eqn:Wf_out}) are truncated in the sum as they are not analytically reducible. Said truncation is determined on the run by the code, given an error tolerance of $10^{-16}$ with respect to the highest value at the zero term of the sum. 
A set of values is calculated for that wavefunction. Eqs.~(\ref{eqn:SSD_diag}) and ~(\ref{eqn:SSD_offdiag}) show that SSD can be computationally expressed as a multiplication of equal or de-phased values of the wave function, and then integrating them. Therefore, from the already-calculated numerical wavefunction, subsets of values are selected to match the conditions of SSD calculations, yielding a list of products to integrate over numerically. The final integrations result in the density matrix components.

To speed up the execution of the code, test were run to determine a tolerance for truncating the sums within the procedures, in such way that allowed for all the simulated instances to be precise and consistent. We performed the calculations in the computational cluster Vera at Chalmers University of Technology, provided by the Swedish National Infrastructure for Computing.

\bibliographystyle{apsrev4-2}
\bibliography{bibliography}

\end{document}